\documentclass[sigconf,nonacm]{acmart}

\usepackage{tikz}
\usepackage{graphicx}
\usepackage{pgfplots}
\pgfplotsset{compat=1.18}
\usepackage{pgfplotstable}
\usepackage{booktabs}
\usepackage{multirow}
\usepackage{listings}
\usepackage{xcolor}
\usepackage{amsmath}
\usepackage{amsthm}
\usepackage{mathtools}
\usepackage{subcaption}
\usepackage{balance}
\usepackage{microtype}
\usepackage{url}
\usepackage{pifont}

\usetikzlibrary{shapes.geometric,arrows.meta,positioning,fit,
                decorations.pathreplacing,calc,patterns,backgrounds}

\definecolor{tbfill}{HTML}{C8DFF5}
\definecolor{tbborder}{HTML}{1A6BBF}
\definecolor{tbtext}{HTML}{0A3A70}
\definecolor{tbpanel}{HTML}{B0D0EF}
\definecolor{hwfill}{HTML}{FAE0A0}
\definecolor{hwborder}{HTML}{9A5F00}
\definecolor{hwtext}{HTML}{5A3000}
\definecolor{hwpanel}{HTML}{F5D080}
\definecolor{dutfill}{HTML}{D4700A}
\definecolor{dutborder}{HTML}{8B3A00}
\definecolor{duttext}{HTML}{FFFFFF}
\definecolor{monfill}{HTML}{B8ECD8}
\definecolor{monborder}{HTML}{0D7A55}
\definecolor{montext}{HTML}{054030}
\definecolor{monpanel}{HTML}{99E0C4}
\definecolor{cbcolor}{HTML}{0A5C40}
\definecolor{dbgcolor}{HTML}{7A3A00}
\definecolor{uidline}{HTML}{8B0000}
\definecolor{lblcolor}{HTML}{333333}
\tikzset{
  tbbox/.style={draw=tbborder,fill=tbfill,line width=1.0pt,
    rounded corners=5pt,minimum width=3.8cm,minimum height=0.75cm,
    align=center,font=\small\bfseries\color{tbtext}},
  hwbox/.style={draw=hwborder,fill=hwfill,line width=1.0pt,
    rounded corners=5pt,minimum width=3.0cm,minimum height=0.75cm,
    align=center,font=\small\bfseries\color{hwtext}},
  dutbox/.style={draw=dutborder,fill=dutfill,line width=1.4pt,
    rounded corners=6pt,minimum width=10.5cm,minimum height=0.70cm,
    align=center,font=\normalsize\bfseries\color{duttext}},
  monbox/.style={draw=monborder,fill=monfill,line width=1.0pt,
    rounded corners=5pt,minimum height=0.75cm,align=center,
    font=\small\bfseries\color{montext}},
  fmain/.style={-{Stealth[length=5pt,width=4pt]},line width=1.1pt,color=black!75},
  fbus/.style={line width=1.4pt,color=black!65},
  fbusarr/.style={-{Stealth[length=5pt,width=4pt]},line width=1.1pt,color=black!65},
  fcb/.style={-{Stealth[length=4pt,width=3.5pt]},line width=1.0pt,
    dashed,dash pattern=on 4pt off 2.5pt,color=cbcolor},
  fdbg/.style={-{Stealth[length=5pt,width=4pt]},line width=1.2pt,color=dbgcolor},
  flbl/.style={font=\scriptsize\itshape\color{lblcolor},fill=white,
    inner sep=1.5pt,rounded corners=1pt},
  fcbLbl/.style={font=\scriptsize\itshape\color{cbcolor},fill=white,
    inner sep=1.5pt,rounded corners=1pt},
  fdbgLbl/.style={font=\scriptsize\bfseries\color{dbgcolor},fill=white,
    inner sep=2pt,rounded corners=2pt},
  fpLbl/.style={font=\footnotesize\bfseries,inner sep=0pt},
  fdots/.style={font=\Large\bfseries,text=black!75,inner sep=0pt},
}

\newtheorem{definition}{Definition}
\newtheorem{theorem}{Theorem}

\lstdefinestyle{svstyle}{
  language=Verilog,
  basicstyle=\ttfamily\scriptsize,
  keywordstyle=\color{blue!70}\bfseries,
  commentstyle=\color{green!50!black}\itshape,
  stringstyle=\color{red!60},
  numbers=left,
  numberstyle=\tiny\color{gray},
  breaklines=true,
  breakatwhitespace=true,
  columns=flexible,
  frame=single,
  rulecolor=\color{gray!30},
  backgroundcolor=\color{gray!5},
  tabsize=2,
  captionpos=b,
  xleftmargin=1.5em,
  xrightmargin=0.5em
}


\begin{document}

\title{A Transaction-Identity Framework for Deterministic
Timeout Root-Cause Isolation in Subsystem and SoC Verification}
\titlenote{A shorter version of this work was accepted in the
Engineering Track at DAC 2026.}

\author{Vikash Kumar}
\email{vikash.kumar4@arm.com}
\renewcommand{\shortauthors}{Kumar}

\begin{abstract}
Simulation timeouts are a recurring class of regression failure in
modern SoC verification, yet existing tools offer no mechanism to
classify their root cause: every timeout manifests as a silent
termination with identical symptom, masking fundamentally different
underlying failure classes.
We present a \emph{progress-based timeout debug framework} that
reframes simulation timeouts as \emph{forward-progress violations}
--- observable, classifiable, and diagnosable at first occurrence
without simulation restart.
The framework introduces a lightweight unique-identifier (UID)
mechanism assigned exclusively at the scenario layer, three
protocol-agnostic progress monitors, and a subsystem telemetry
agent that correlates per-channel RTL state with transaction
identity to produce three-layer diagnostic reports spanning
sequence, RTL, and bus layers.
We validate the framework across three AMBA protocol DUTs
(AHB-Lite DMA, AXI-Lite DMA, AHB2APB bridge) covering nine
injected fault scenarios in three distinct failure classes.
The framework detects all nine faults at first occurrence with
zero re-runs, identifies failures invisible to conventional
scoreboards, and ports across protocols with a shared monitor
core requiring zero modification.
The approach generalises to any transaction-oriented block ---
DMA engines, bridges, interconnects, and coherency agents ---
where a request-to-completion lifecycle can be instrumented.
\end{abstract}


\maketitle

\section{Introduction}

Functional verification consumes a majority of project time,
57\% on average in the 2014 Wilson study~\cite{foster2015dac}, and
timeout failures are among the hardest to debug.
Timeouts cannot be set aside, because sign-off requires a clean
regression, including its timeouts~\cite{kumar2026ch8}.
The burden is not easing: historically about 30\% of IC/ASIC
projects achieved first-silicon success~\cite{wilson2022}, whereas
the 2024 Wilson study reports only 14\%, the lowest in two
decades~\cite{wilson2024}.
Unlike assertion violations or scoreboard mismatches --- which carry
inherent diagnostic context --- a simulation timeout yields a single
terminal message: \texttt{\$fatal: Global simulation timeout.}
No channel, no transaction, no protocol layer, no ownership.

The fundamental difficulty is that \emph{every timeout looks
identical from the outside, yet every timeout is a unique failure
underneath}.
A bus stall, a missing completion write, a suppressed interrupt
clear, and a credit-exhausted interconnect all manifest as identical
silent hangs.
They cannot be bucketed. They cannot share a fix. Each requires
independent manual investigation before any engineer can assign
ownership.

\subsection{Our Observation}

We observe that simulation timeouts are not fundamentally failures
of the design --- they are \emph{failures of observability}.
Reframing timeouts as missing observability transforms the problem:
instead of asking \emph{``why did the simulation time out?''} we
ask \emph{``where did this transaction's forward progress stop?''}

This reframing enables a deterministic debug methodology grounded
in two observations: (1)~Every transaction-oriented block ---
DMA engines, bridges, interconnects, PCIe endpoints, cache
coherency agents --- has a well-defined lifecycle:
\emph{submission} $\to$ \emph{processing} $\to$
\emph{completion}. A timeout means this lifecycle terminated
prematurely.
(2)~RTL designs invariably expose FSM state and progress counters
through debug status registers already present in production IP,
sufficient to detect forward-progress violations within tens of
cycles of onset.
The framework therefore improves debug quality generally:
any simulation hang caused by a stalled transaction lifecycle
becomes classifiable at first occurrence, regardless of protocol,
design pattern, or failure class.

\subsection{Contributions}

This paper makes the following contributions:
\begin{enumerate}
\item A formal model of \emph{forward-progress violation} in
      transaction-oriented hardware verification
      (\S\ref{sec:framework}).
\item A \emph{UID-based transaction identity mechanism} that is
      purely TB-side, requiring zero modifications to RTL, VIP,
      or protocol infrastructure (\S\ref{sec:uid}).
\item Three \emph{protocol-agnostic progress monitors} and a
      \emph{subsystem telemetry agent} producing deterministic
      three-layer diagnostic reports at first fault occurrence
      (\S\ref{sec:monitors}).
\item Experimental validation across three AMBA DUTs spanning
      two design patterns and three bus protocols, demonstrating
      zero re-run first-occurrence classification on nine fault
      scenarios (\S\ref{sec:experiments}).
\end{enumerate}

\section{Background and Motivation}
\label{sec:background}

\subsection{The Timeout Debug Problem}

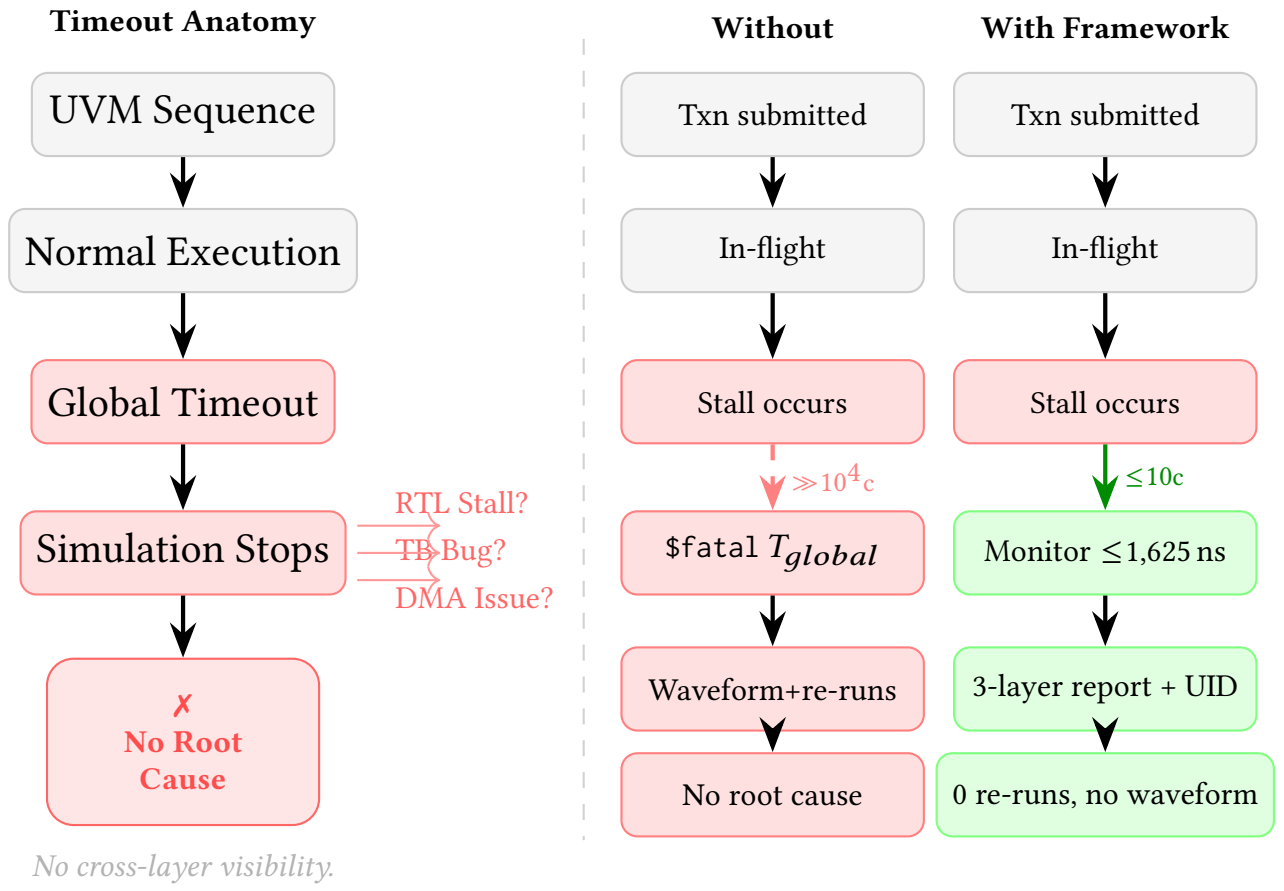
\begin{figure}[t]
\centering
\begin{tikzpicture}[font=\small,
  box/.style={draw,rounded corners=3pt,minimum width=2.0cm,
              minimum height=0.55cm,align=center},
  redbox/.style={box,fill=red!12,draw=red!50},
  greenbox/.style={box,fill=green!12,draw=green!50},
  graybox/.style={box,fill=gray!8,draw=gray!40},
  norc/.style={draw=red!60,fill=red!10,rounded corners=5pt,
               minimum width=1.8cm,minimum height=1.1cm,align=center,
               font=\scriptsize\bfseries\color{red!70}},
  arr/.style={-Stealth,thick}]

\node[graybox,minimum width=2.0cm](uvm)  at (-2.3,4.5){UVM Sequence};
\node[graybox,minimum width=2.0cm](nex)  at (-2.3,3.6){Normal Execution};
\node[redbox, minimum width=2.0cm](gto)  at (-2.3,2.6){Global Timeout};
\node[redbox, minimum width=2.0cm](sst)  at (-2.3,1.6){Simulation Stops};
\node[norc](nrc) at (-2.3,0.35){\textbf{\ding{55}}\\No Root\\Cause};
\draw[arr](uvm)--(nex);
\draw[arr](nex)--(gto);
\draw[arr](gto)--(sst);
\draw[arr](sst)--(nrc);
\node[font=\scriptsize,text=red!60,right=6pt] at (sst.east)
  {\begin{tabular}{@{}l@{}}RTL Stall?\\[2pt]TB Bug?\\[2pt]DMA Issue?\end{tabular}};
\draw[->,red!40,thin](sst.east)++( 2pt, 0.18cm)--++(0.55cm,0);
\draw[->,red!40,thin](sst.east)++( 2pt, 0.00cm)--++(0.55cm,0);
\draw[->,red!40,thin](sst.east)++(2pt,-0.18cm)--++(0.55cm,0);
\node[font=\scriptsize\itshape,text=gray!60,below=2pt of nrc]
  {No cross-layer visibility.};
\node[above=3pt of uvm,font=\bfseries\scriptsize]{Timeout Anatomy};

\draw[gray!35,dashed] (0.35,5.0)--(0.35,-0.3);

\node[graybox](sub)  at (1.6,4.5){\scriptsize Txn submitted};
\node[graybox](inf)  at (1.6,3.6){\scriptsize In-flight};
\node[redbox] (stl)  at (1.6,2.6){\scriptsize Stall occurs};
\node[redbox] (to)   at (1.6,1.6){\scriptsize\texttt{\$fatal} $T_{global}$};
\node[redbox] (inv)  at (1.6,0.7){\scriptsize Waveform+re-runs};
\node[redbox] (noc)  at (1.6,0.0){\scriptsize No root cause};
\draw[arr](sub)--(inf);
\draw[arr](inf)--(stl);
\draw[arr,dashed,red!50](stl)--
  node[right,font=\tiny]{${\gg}10^4$c}(to);
\draw[arr](to)--(inv);
\draw[arr](inv)--(noc);
\node[above=3pt of sub,font=\bfseries\scriptsize]{Without};

\node[graybox]  (sub2) at (3.8,4.5){\scriptsize Txn submitted};
\node[graybox]  (inf2) at (3.8,3.6){\scriptsize In-flight};
\node[redbox]   (stl2) at (3.8,2.6){\scriptsize Stall occurs};
\node[greenbox] (mon)  at (3.8,1.6){\scriptsize Monitor $\leq$1{,}625\,ns};
\node[greenbox] (rep)  at (3.8,0.7){\scriptsize 3-layer report + UID};
\node[greenbox] (rr)   at (3.8,0.0){\scriptsize 0 re-runs, no waveform};
\draw[arr](sub2)--(inf2);
\draw[arr](inf2)--(stl2);
\draw[arr,green!55!black,thick](stl2)--
  node[right,font=\tiny]{${\leq}10$c}(mon);
\draw[arr](mon)--(rep);
\draw[arr](rep)--(rr);
\node[above=3pt of sub2,font=\bfseries\scriptsize]{With Framework};
\end{tikzpicture}
\caption{\textit{Left:} Timeout anatomy --- a UVM sequence hangs silently
  until the global timeout fires, yielding no root-cause context:
  RTL stall, testbench bug, and DMA issue are observationally
  identical. \textit{Right:} The framework transforms this into a
  classified, first-occurrence diagnostic: a progress monitor fires
  within tens of cycles, providing a three-layer report with zero
  re-runs and no waveform dump required.}
\label{fig:comparison}
\end{figure}

Figure~\ref{fig:comparison} illustrates the core problem.
In a typical regression the global simulation timeout is set at
$10^6$\,ns or longer. When a fault occurs early, the design hangs
silently until the timeout fires, hundreds of thousands of cycles
later. The engineer receives: \texttt{\$fatal: Global simulation
timeout.} No channel, no transaction identity, no FSM state.

Re-running with waveform dumping is expensive and often insufficient.
Timeout failures routinely require several re-runs before root
cause is established.

\subsection{Why Existing Approaches Are Insufficient}

UVM's built-in timeout mechanisms detect expiry but provide no
diagnostic context about which transaction stalled or
why~\cite{uvmref}.
SVA provides signal-level liveness checking but cannot carry
transaction identity across protocol layers~\cite{sva2017}.
Commercial VIP analyzers detect bus-level rule violations but do
not correlate violations to scenario-layer transaction identity,
and post-mortem waveform tools require a separate debug pass.

The fundamental gap is \textbf{cross-layer causal attribution}:
to the best of our knowledge, no surveyed approach (Section~\ref{sec:related}) connects a scenario-layer descriptor
submission to an RTL-layer FSM freeze to a bus-layer signal
stall under a single unified transaction identity.

\section{Framework Architecture}
\label{sec:framework}

\subsection{Formal Model}
\label{sec:formal}

We model a transaction-oriented block as a tuple
$\mathcal{S} = (Q, \Sigma, \delta, q_0, F)$ where $Q$ is a finite
set of FSM states, $\Sigma$ is the input alphabet (protocol signals),
$\delta{:}\,Q{\times}\Sigma{\to}Q$ is the transition function,
$q_0{\in}Q$ is the initial state, and $F{\subseteq}Q$ is the set
of completion states.

\begin{definition}[Transaction Lifecycle]
A \emph{transaction lifecycle} $\mathcal{L}$ is a tuple
$(u,\,t_s,\,t_c,\,\pi)$ where $u\in\mathcal{U}$ is a globally
unique identifier, $t_s$ is the submission timestamp, $t_c$ is the
completion timestamp (or $\infty$ if not completed), and
$\pi{=}(q_0,q_1,\ldots,q_k)$ is the sequence of FSM states
traversed.
\end{definition}

\begin{definition}[Forward-Progress Violation]
\label{def:fpv}
A transaction $\mathcal{L}$ exhibits a \emph{forward-progress
violation} at time $t^*$ if there exist a waiting state
$q_w{\in}Q{\setminus}F$ and a threshold $\tau{\in}\mathbb{N}^+$
such that:
\begin{equation}
\begin{split}
  \exists\,t^*{>}t_s:\;
  \forall\,t\in[t^*{-}\tau,\,t^*],\\
  q(t){=}q_w \;\wedge\; c(t){=}c(t^*{-}\tau)
\end{split}
  \label{eq:fpv}
\end{equation}
where $q(t)$ is the FSM state and $c(t)$ is the progress counter
(beat count, writeback beat, or ACK counter) at time~$t$.
\end{definition}

Intuitively, a violation occurs when a channel remains in a
non-terminal state with a frozen progress counter for $\tau$
consecutive cycles. The threshold $\tau$ is configurable per
monitor instance. This definition captures a \emph{liveness}
property~\cite{manna1995} --- the guarantee that
``something good eventually happens'' --- as distinct from
safety properties checked by conventional scoreboards.

\begin{definition}[UID Uniqueness Invariant]
Let $\mathcal{T}{=}\{\mathcal{L}_1,\ldots,\mathcal{L}_n\}$ be all transaction
lifecycles in a simulation run. The \emph{UID uniqueness
invariant} holds iff:
\begin{equation}
  \forall\,i{\neq}j:\; u_i \neq u_j
  \label{eq:uid_unique}
\end{equation}
Violation of~\eqref{eq:uid_unique} is a testbench authoring error
and invalidates all diagnostic outputs; the framework enforces this
invariant at runtime via \texttt{uvm\_fatal}.
\end{definition}

\begin{theorem}[Detection Bound]
\label{thm:detection}
Under the framework, a forward-progress violation satisfying
Definition~\ref{def:fpv} is detected no later than
$t^*{+}\epsilon$ where $\epsilon{\leq}1$ simulation clock cycle.
The detection advantage over the global timeout $T_{global}$ is:
\begin{equation}
  \Delta_{\mathrm{detect}} = T_{global} - t^* - \epsilon
  \;\approx\; T_{global} - t^*
  \label{eq:advantage}
\end{equation}
\end{theorem}
\begin{proof}[Proof sketch]
The \texttt{descriptor\_progress\_monitor} evaluates
condition~\eqref{eq:fpv} on every rising clock edge. If the
condition becomes true at cycle $t^*$, the monitor's next
evaluation at $t^*{+}\epsilon$ will detect it. Since
$T_{global}{\gg}t^*$ in all practical configurations,
$\Delta_{\mathrm{detect}}$ is strictly positive.
\end{proof}

\subsection{UID-Based Transaction Identity}
\label{sec:uid}

The UID is assigned at the scenario layer, the level at which test
scenarios are designed and implemented~\cite{kumar2026ch4}.

\begin{figure*}[!t]
\centering
\begin{minipage}[t]{0.61\textwidth}
  \vspace{0pt}%
  {\sffamily
\definecolor{tbfill}{HTML}{BDD9F5}
\definecolor{tbborder}{HTML}{1A6BBF}
\definecolor{tbtext}{HTML}{09306B}
\definecolor{tbpanel}{HTML}{A8CCF0}
\definecolor{hwfill}{HTML}{F5D88A}
\definecolor{hwborder}{HTML}{8B4A00}
\definecolor{hwtext}{HTML}{4A2800}
\definecolor{hwpanel}{HTML}{EEC96A}
\definecolor{monfill}{HTML}{A8E8C8}
\definecolor{monborder}{HTML}{0A6B48}
\definecolor{montext}{HTML}{053525}
\definecolor{monpanel}{HTML}{88DDB0}
\definecolor{dutfill}{HTML}{2E5090}
\definecolor{dutborder}{HTML}{1A3060}
\definecolor{duttext}{HTML}{FFFFFF}
\definecolor{cbcolor}{HTML}{085C38}
\definecolor{dbgcolor}{HTML}{6B3200}
\definecolor{uidline}{HTML}{8B1A1A}
\definecolor{lblcolor}{HTML}{333333}
\tikzset{
  tbbox/.style={draw=tbborder,fill=tbfill,line width=0.9pt,rounded corners=5pt,
    minimum width=3.8cm,minimum height=0.75cm,align=center,
    font=\small\bfseries\color{tbtext}},
  hwbox/.style={draw=hwborder,fill=hwfill,line width=0.9pt,rounded corners=5pt,
    minimum width=3.0cm,minimum height=0.75cm,align=center,
    font=\small\bfseries\color{hwtext}},
  dutbox/.style={draw=dutborder,fill=dutfill,line width=1.3pt,rounded corners=6pt,
    minimum width=7.0cm,minimum height=1.0cm,align=center,
    font=\normalsize\bfseries\color{duttext}},
  monbox/.style={draw=monborder,fill=monfill,line width=0.9pt,rounded corners=5pt,
    minimum height=0.75cm,align=center,
    font=\small\bfseries\color{montext}},
  main/.style={-{Stealth[length=5pt,width=4pt]},line width=1.1pt,color=black!70},
  bus/.style={line width=1.4pt,color=black!65},
  busarr/.style={-{Stealth[length=5pt,width=4pt]},line width=1.1pt,color=black!65},
  cb/.style={-{Stealth[length=4pt,width=3.5pt]},line width=1.0pt,
    dashed,dash pattern=on 4pt off 2.5pt,color=cbcolor},
  dbg/.style={-{Stealth[length=5pt,width=4pt]},line width=1.2pt,color=dbgcolor},
  mon/.style={-{Stealth[length=4pt,width=3.5pt]},line width=0.8pt,
    dotted,color=cbcolor},
  lbl/.style={font=\scriptsize\itshape\color{lblcolor},fill=white,
    inner sep=1.5pt,rounded corners=1pt},
  cbLbl/.style={font=\scriptsize\itshape\color{cbcolor},fill=white,
    inner sep=1.5pt,rounded corners=1pt},
  dbgLbl/.style={font=\scriptsize\bfseries\color{dbgcolor},fill=white,
    inner sep=2pt,rounded corners=2pt},
  pLbl/.style={font=\footnotesize\bfseries,inner sep=0pt},
  dots/.style={font=\Large\bfseries,text=black!60,inner sep=0pt},
}

\resizebox{\linewidth}{!}{%
\begin{tikzpicture}

\node[tbbox](seq) at (0,     0cm)  {Scenario Layer};
\node[tbbox](drv) at (0, -1.55cm) {SS Driver};
\node[tbbox](ssm) at (0, -3.80cm) {SS Monitor};
\node[tbbox](chk) at (0, -5.35cm) {Checker};
\node[tbbox](tel) at (0, -6.90cm) {Telemetry Agent};
\node[monbox,minimum width=3.8cm]
             (lft) at (0, -8.45cm) {\texttt{uid\_lifecycle\_tracker}};

\node[hwbox](vipd1) at ( 6.5cm,-1.55cm){VIP Driver 1};
\node[dots]         at ( 9.0cm,-1.55cm){\textbf{. . .}};
\node[hwbox](vipdn) at (11.5cm,-1.55cm){VIP Driver $N$};

\node[dutbox](dut)  at ( 9.0cm,-3.20cm){DUT};

\node[hwbox](vipm1) at ( 6.5cm,-4.90cm){VIP Monitor 1};
\node[dots]         at ( 9.0cm,-4.90cm){\textbf{. . .}};
\node[hwbox](vipmpn)at (11.5cm,-4.90cm){VIP Monitor $N$};

\node[monbox,minimum width=3.9cm]
             (dpm) at (0,    -10.8cm){\texttt{desc\_progress\_monitor}};
\node[monbox,minimum width=4.5cm]
             (phm) at ( 9.0cm,-10.8cm){\texttt{protocol\_handshake\_monitor}};

\begin{scope}[on background layer]
  \node[draw=tbborder,fill=tbpanel,line width=0.5pt,rounded corners=8pt,
        opacity=0.45,fit=(seq)(drv)(ssm)(tel)(chk)(lft),inner sep=12pt](tbp){};
  \node[draw=hwborder,fill=hwpanel,line width=0.5pt,rounded corners=8pt,
        opacity=0.45,fit=(vipd1)(vipdn)(dut)(vipm1)(vipmpn),inner sep=5pt](hwp){};
  \node[draw=monborder,fill=monpanel,line width=0.5pt,rounded corners=8pt,
        opacity=0.45,fit=(dpm)(phm),inner sep=10pt](monp){};
\end{scope}

\node[pLbl,color=tbtext, above=9pt of tbp.north]{Testbench (TB) Side};
\node[pLbl,color=hwtext] at (9.0cm, 1.55cm){VIP / DUT Side};
\node[lbl] at (9.0cm,-0.10cm){start\_item() / finish\_item() per VIP};
\node[pLbl,color=montext,below=7pt of monp.south]{Protocol-Agnostic Progress Monitors};

\draw[uidline,line width=1.1pt,dash pattern=on 5pt off 3pt]
  (4cm,1.2cm)--(4cm,-11.8cm);
\node[font=\scriptsize\itshape\color{uidline},rotate=90]
  at (4.28cm,-4.5cm){Zero UID Awareness $\longrightarrow$};

\draw[main](seq)--(drv) node[lbl,midway,right=3pt]{SS\_txn + UID};
\draw[main](drv)--(ssm) node[lbl,midway,right=3pt]{req + UID};
\draw[main](ssm)--(chk) node[lbl,midway,right=3pt]{UID-tagged cmpl};
\draw[cb]  (chk)--(tel) node[lbl,midway,right=3pt]{uid\_completed()};
\draw[mon]
  (ssm.east)
  --(2.6cm,-3.80cm)
  --(2.6cm,-6.90cm)
  --(tel.east)
  node[lbl,pos=0.60,right=3pt]{descriptor info};

\draw[bus](drv.east)--(4.5cm,-1.55cm);
\draw[bus](4.5cm,-1.55cm)--(4.5cm,-0.55cm);
\draw[bus](4.5cm,-0.55cm)--(11.5cm,-0.55cm);
\draw[busarr]( 6.5cm,-0.55cm)--(vipd1.north);
\draw[busarr](11.5cm,-0.55cm)--(vipdn.north);

\draw[main](vipd1.south)--($(dut.north)+(-2.5cm,0)$)
  node[lbl,midway,left=3pt]{bus signals};
\draw[main](vipdn.south)--($(dut.north)+(2.5cm,0)$)
  node[lbl,midway,right=3pt]{bus signals};

\draw[main]($(dut.south)+(-2.5cm,0)$)--(vipm1.north)
  node[lbl,midway,right=3pt]{completion};
\draw[main]($(dut.south)+(2.5cm,0)$)--(vipmpn.north)
  node[lbl,midway,left=3pt]{completion};

\draw[bus](vipm1.south) --( 6.5cm,-5.80cm);
\draw[bus](vipmpn.south)--(11.5cm,-5.80cm);
\draw[bus]( 6.5cm,-5.80cm)--(4.7cm,-5.80cm);
\draw[bus](11.5cm,-5.80cm)--(4.7cm,-5.80cm);
\draw[busarr](4.7cm,-5.80cm)--(4.7cm,-3.80cm)--(ssm.east);
\node[lbl,right=4pt] at (4.7cm,-6.30cm){TLM AP $\times N$};

\draw[cb]
  (ssm.west)
  --(-2.2cm,-3.80cm)
  --(-2.2cm,-8.45cm)
  --(lft.west);
\node[cbLbl,rotate=90] at (-2.2cm,-6.12cm){desc\_born()};
\draw[mon](tel)--(lft) node[lbl,midway,right=3pt]{desc\_live\_info()};

\draw[cb]
  (dpm.west)
  --(-2.7cm,-10.8cm)
  --(-2.7cm,-6.90cm)
  --(tel.west);
\node[cbLbl,rotate=90] at (-2.7cm,-8.85cm){on\_stall()};

\draw[cb]
  (phm.north)
  --( 9.0cm,-6.80cm)
  --(4.5cm, -6.80cm)
  --(4.5cm, -6.90cm)
  --(tel.east);
\node[cbLbl] at (7.0cm,-6.55cm){on\_handshake\_stall()};

\draw[dbg]
  (dut.east)
  --(13.3cm,-3.20cm)
  --(13.3cm,-9.9cm)
  --(0cm,   -9.9cm)
  --(dpm.north);
\node[dbgLbl] at (7.0cm,-9.65cm)
  {debug\_if \textnormal{(RTL state → Telemetry Agent)}};

\end{tikzpicture}
}}
  \caption{Framework architecture (left) and design properties (right).
    The SS~Monitor feeds the Checker (UID-tagged completion, for
    correctness checking) and the Telemetry Agent (always-on
    descriptor info, dotted path). The Telemetry Agent notifies
    \texttt{uid\_lifecycle\_tracker} via \texttt{desc\_live\_info()} on
    completion; the SS~Monitor registers submissions via
    \texttt{desc\_born()}. Progress monitors fire \texttt{on\_stall}
    and \texttt{on\_handshake\_stall} callbacks into the Telemetry
    Agent. Dashed red line marks the UID boundary.}
  \label{fig:arch}
\end{minipage}%
\hfill
\begin{minipage}[t]{0.36\textwidth}
  \vspace{0pt}%
  \raggedright
  {\small\textbf{Monitor Taxonomy}\\
  \textit{(protocol-agnostic, zero edits across DUTs)}}
  \smallskip

\setlength{\tabcolsep}{2.5pt}
\begin{tabular}{@{}p{1.85cm}p{2.2cm}cp{0.75cm}@{}}
\toprule
\textbf{Monitor} & \textbf{Detects} & \textbf{LOC} & \textbf{Fault} \\
\midrule
\texttt{desc\_\allowbreak progress\_\allowbreak mon}
  & FSM frozen; beat count frozen & 119 & F1, F2 \\[2pt]
\texttt{proto\_\allowbreak handshake\_\allowbreak mon}
  & Stuck awaiting ACK / credit & 51  & F3 \\[2pt]
\texttt{uid\_\allowbreak lifecycle\_\allowbreak tracker}
  & UID submitted, never completed & 145 & F3$^\dagger$ \\[2pt]
\texttt{debug\_if}
  & Status reg.\ interface (glue) & 38  & --- \\
\midrule
\textbf{Total} & \textit{Zero edits, all protocols} & \textbf{353} & \\
\bottomrule
\multicolumn{4}{@{}p{5.8cm}@{}}
  {\scriptsize $^\dagger$F3/APB: end-of-test check.} \\
\end{tabular}

\smallskip
\begin{tikzpicture}[font=\scriptsize]
  \fill[blue!8]  (0,0) rectangle (2.1,0.70);
  \fill[red!5]   (2.3,0) rectangle (5.3,0.70);
  \draw[blue!40,line width=0.4pt] (0,0) rectangle (2.1,0.70);
  \draw[red!35, line width=0.4pt] (2.3,0) rectangle (5.3,0.70);
  \draw[uidline,dashed,line width=0.7pt] (2.2,0.9)--(2.2,-0.1);
  \node[blue!70,font=\scriptsize\bfseries] at (1.05,0.45){TB Side};
  \node[red!60, font=\scriptsize\bfseries] at (3.80,0.45){VIP / DUT};
  \node[font=\tiny,text=blue!55] at (1.05,0.18){UID lives here};
  \node[font=\tiny,text=red!50]  at (3.80,0.18){zero UID awareness};
\end{tikzpicture}

\medskip
{\small\textbf{Zero-Modification Contract}}
\smallskip

\setlength{\tabcolsep}{3pt}
\begin{tabular}{@{}lc@{}}
\toprule
\textbf{Property} & \textbf{Value} \\
\midrule
RTL modifications       & 0 \\
VIP modifications       & 0 \\
Protocol changes        & 0 \\
UID field width         & 32-bit \\
Match key               & \texttt{cmpl\_addr} \\
Monitor edits (3 DUTs)  & 0 \\
\bottomrule
\end{tabular}
\end{minipage}
\end{figure*}

The central design principle is that \emph{transaction identity is
a testbench concept, not a hardware concept}.
Each transaction is assigned a UID at the scenario layer:
\begin{equation}
  \texttt{SS\_txn} \;=\; \langle\,\texttt{VIP\_txn},\;\texttt{UID}\,\rangle
  \label{eq:sstxn}
\end{equation}
where \texttt{SS\_txn} is a tuple containing the standard VIP
transaction item (with all protocol-defined fields) plus exactly
one additional field: a 32-bit UID.
The VIP drives the bus from \texttt{VIP\_txn} alone.
The RTL processes the transaction from bus signals alone.
Neither component has any awareness of the UID.

Listing~\ref{lst:uid} shows the two-layer pattern.
The scenario assigns the UID to the \texttt{SS\_txn} item and
passes it to the \textbf{SS Driver}, which is responsible for
dispatching the VIP transaction items to the appropriate VIP
sequencers via \texttt{start\_item}/\texttt{finish\_item}.
Form~(a) is the single-VIP pattern from the controlled
experiments; Form~(b) shows the SS Driver fanning out
concurrently to $N$ VIP sequencers while the UID remains
in the SS\_txn --- never crossing into the VIP items.

\begin{lstlisting}[style=svstyle,
  caption={UID assignment and dispatch pattern.
  \textbf{(a) Single-VIP:} scenario assigns UID to \texttt{SS\_txn};
  SS Driver calls \texttt{start\_item}/\texttt{finish\_item} on
  the VIP sequencer.
  \textbf{(b) Multi-VIP:} scenario propagates UID to all per-VIP
  items; SS Driver fans out concurrently to $N$ VIP sequencers.
  The UID boundary is respected --- VIP items carry no UID field.},
  label=lst:uid]
// --- (a) Single-VIP: scenario assigns UID, SS Driver dispatches ---
task scenario_seq::body();
  ss_txn t = ss_txn::type_id::create("t");
  t.uid = {process_id, scenario_id, txn_id++}; // assigned once
  ss_driver.drive(t);          // SS Driver dispatches to VIP
endtask

// SS Driver: receives SS_txn, dispatches VIP_txn to VIP sequencer
task ss_driver::drive(ss_txn t);
  start_item(t.vip_item, -1, vip_sqr);
  finish_item(t.vip_item, -1);
endtask

// --- (b) Multi-VIP: SS Driver fans out to N VIP sequencers ---
task soc_scenario_seq::body();
  soc_txn t = soc_txn::type_id::create("t");
  t.uid = {process_id, scenario_id, txn_id++}; // assigned once
  t.a_item.uid = t.uid; // propagated unchanged to each VIP item
  t.b_item.uid = t.uid;
  ss_driver.drive_multi(t);    // SS Driver handles fan-out
endtask

// SS Driver: concurrent dispatch -- single UID spans N interfaces
task ss_driver::drive_multi(soc_txn t);
  fork
    begin
      start_item(t.a_item, -1, vipA_sqr);
      finish_item(t.a_item, -1);
    end
    begin
      start_item(t.b_item, -1, vipB_sqr);
      finish_item(t.b_item, -1);
    end
  join
endtask
\end{lstlisting}

The monitoring infrastructure is identical in both forms ---
no changes to the SS Monitor pending queue or progress monitors
are required when scaling from single-VIP to multi-VIP deployment.

\noindent\textbf{Completion correlation.}
The SS Monitor correlates a bus-observed completion back to its
originating transaction using \texttt{cmpl\_addr} --- a
protocol-defined field already present in the VIP transaction
item --- as a lookup key into the TB-side pending queue:
\begin{equation}
  \mathrm{match}(a) =
  \bigl\{\,i \mid
  \texttt{pending}[i].\texttt{cmpl\_addr} = a\,\bigr\}
  \label{eq:match}
\end{equation}
The matched entry carries the UID, forwarded to the checker.
This requires zero changes to any VIP, RTL, or protocol.

\noindent\textbf{Generalised match key model.}
The use of \texttt{cmpl\_addr} as the match key is one
instantiation of a general principle: the match key is any
protocol-defined field that uniquely identifies a completion
relative to its originating request in the TB-side pending queue.
The framework is parameterised over this choice:

\begin{equation}
  \mathrm{match\_key}(p) = \begin{cases}
    \texttt{cmpl\_addr}       & \text{AHB-Lite, AXI-Lite, APB} \\
    \texttt{ARID}/\texttt{AWID} & \text{AXI4 (out-of-order)} \\
    \texttt{TxnID}            & \text{CHI, PCIe TLP} \\
  \end{cases}
  \label{eq:matchkey}
\end{equation}

For AXI4 with multiple outstanding transactions, \texttt{ARID}
and \texttt{AWID} provide per-transaction identifiers: the SS
Driver registers $\{\texttt{ARID} \to \texttt{UID}\}$ at
submission time, and the SS Monitor extracts the UID when the
response arrives with the matching \texttt{RID}.
This is strictly more robust than address-based matching because
protocol IDs are designed for out-of-order correlation and
appear on every response beat.
For CHI and PCIe, \texttt{TxnID} serves the same role.
The \texttt{cmpl\_addr} instantiation is validated experimentally
across three protocols in \S\ref{sec:experiments}--\ref{sec:results};
the \texttt{TxnID} instantiation follows the same mechanism but is
not evaluated in this paper.
The pending-queue mechanism and monitoring infrastructure are
identical across all instantiations --- only the match key changes.

\subsection{Progress Monitors}
\label{sec:monitors}

The framework defines three monitor classes, implemented as
testbench components~\cite{kumar2026ch3}, all observing RTL state
through the \texttt{debug\_if} status register interface.

\noindent\textbf{\texttt{descriptor\_progress\_\allowbreak monitor}.}
Detects forward-progress violations per Definition~\ref{def:fpv} by evaluating
equation~\eqref{eq:fpv} on every clock edge for each channel. Also
implements a \emph{no-activity watchdog}: if the pending queue is
non-empty and no bus transaction is observed for
$\tau_{\mathrm{quiet}}$ consecutive cycles, issues
\texttt{uvm\_fatal} before global timeout fires, covering
credit-starvation and flow-control deadlock scenarios.

\noindent\textbf{\texttt{protocol\_handshake\_\allowbreak monitor}.}
Detects channels stuck awaiting an external acknowledgement
(IRQ clear, AXI~\texttt{BVALID}, CHI~\texttt{CompAck}, etc.).
Parameterized by \texttt{WAIT\_STATE} and \texttt{ACK\_SIGNAL},
configured per-protocol in the environment without modifying the
monitor. Distinguishes: (a)~ACK never arrives (firmware/TB bug),
and (b)~ACK arrives but RTL ignores it (RTL bug).

\noindent\textbf{\texttt{uid\_lifecycle\_\allowbreak tracker}.}
Records per-UID RTL state (channel, FSM state, progress counter)
at every clock cycle. On stall detection, freezes the snapshot to
prevent recovery from overwriting diagnostic context. Provides the
RTL layer of the three-layer telemetry report.
The SS~Monitor fires \texttt{desc\_born()} at submission and the
Telemetry Agent fires \texttt{desc\_live\_info()} at completion, together
tracking the full birth-to-death journey of every descriptor.
UIDs present in the submitted set but absent from the completed
set at end-of-test constitute an end-of-test liveness violation
(F3/APB, Table~\ref{tab:detection}).

\noindent\textbf{Checker.}
The Checker receives the UID-tagged completion from the SS~Monitor
and performs an expected-vs-actual correctness check (src, dst,
length, data) --- a conventional out-of-order scoreboard augmented
with UID tagging. The Checker operates independently of the
Telemetry Agent: correctness checking and liveness monitoring are
parallel, complementary paths.

\subsection{Three-Layer Telemetry}

The telemetry agent is an always-on component: it continuously
correlates descriptor information (src, dst, length, UID ---
supplied by the SS~Monitor at submission via the dotted
\texttt{descriptor info} path) with live RTL state (channel,
FSM state, beat count --- read from the \texttt{debug\_if}
status register interface on every clock cycle).
Because it maintains a complete, continuously-updated record of
every in-flight descriptor, when \texttt{on\_stall()} fires,
the telemetry agent already holds all three layers of diagnostic
context and immediately freezes its snapshot.
On a successful completion the Telemetry Agent fires
\texttt{desc\_live\_info()} to close the descriptor's lifecycle record
in the \texttt{uid\_lifecycle\_tracker}; this is independent of
the Checker's \texttt{uid\_completed()} correctness path.
The resulting structured report is:
\begin{equation}
\begin{split}
\mathcal{R}(u) =\;
&\underbrace{\langle t_s,\,\mathrm{src},\,\mathrm{dst},\,
  \mathrm{cmpl}\rangle}_{\text{Sequence Layer}}
\;\Big\|\;
\underbrace{\langle \mathrm{ch},\,q_w,\,c_{\mathrm{frz}},\,
  t^*\rangle}_{\text{RTL Layer}}\\
&\Big\|\;
\underbrace{\langle a_{\mathrm{stall}},\,\tau,\,
  t_{\mathrm{det}}\rangle}_{\text{Bus Layer}}
\end{split}
\label{eq:report}
\end{equation}
where $\|$ denotes concatenation.
The sequence layer carries the descriptor identity (UID, src, dst,
submission time); the RTL layer carries the frozen FSM location
and progress counter; the bus layer carries the stall address and
duration from \texttt{debug\_if}.
An engineer reading the report can assign ownership immediately ---
no re-run, no waveform dump, no further investigation required.

\section{Experimental Setup}
\label{sec:experiments}

\subsection{Designs Under Test}

We validate on three DUTs covering two design patterns and three
AMBA bus protocols~\cite{arm2023}:

\begin{enumerate}
\item \textbf{AHB-Lite DMA} (2-channel, 1{,}260 lines RTL):
  Descriptor-based memory mover with 5-deep queue per channel,
  out-of-order completion. F2 demonstrates victim identification
  across 8 concurrent in-flight descriptors.

\item \textbf{AXI-Lite DMA} (1-channel, 937 lines RTL):
  Same descriptor pattern on AXI-Lite. Validates portability
  across a fundamentally different handshake model.

\item \textbf{AHB2APB Bridge} (586 lines RTL):
  Protocol translator with no descriptor queue. Validates
  framework applicability to a different design pattern
  (6-state FSM: \textsc{Idle}${\to}$\textsc{Setup}${\to}$%
  \textsc{Access}${\to}$\textsc{RegRd}${\to}$\textsc{Err}%
  ${\to}$\textsc{Err2}).
\end{enumerate}

All experiments: Questa FSE Intel FPGA Edition-64 v2021.2,
UVM~1.1d, March 2026.

\subsection{Fault Injection}

Three fault classes are injected across all DUTs:

\begin{itemize}
\item \textbf{F1 --- Bus/Slave Stall}: Responder withholds
  ready/valid (AHB \texttt{HREADY}=0; AXI \texttt{RVALID}
  low; APB \texttt{PREADY}=0). Stalls channel in data transfer.
  Owner: interconnect or bus slave.

\item \textbf{F2 --- Missing Completion}: Completion write blocked
  at \texttt{cmpl\_addr} (AHB/AXI WRITEBACK stall; APB: PSLVERR
  causing silent transaction loss). Owner: memory subsystem.

\item \textbf{F3 --- Handshake Suppression}: ACK never issued
  (DMA: \texttt{IRQ\_CLEAR} withheld; Bridge: error path).
  Channel completes data transfer correctly but cannot accept
  the next descriptor. Owner: firmware or testbench.
\end{itemize}

\noindent\textbf{Note on APB F2/F3.}
The bridge has no descriptor queue or IRQ state, so F2 tests
error path entry via PSLVERR assertion (detected by
\texttt{apb\_error\_monitor} at 255\,ns), and F3 tests silent
transaction loss detected at end-of-test by
\texttt{uid\_lifecycle\_tracker}.

\section{Results}
\label{sec:results}

\subsection{Fault Detection Summary}

Table~\ref{tab:detection} presents complete results. The framework
detects all nine fault scenarios at first occurrence with zero
re-runs in every case.
Eight are detected in real time; the ninth, F3 on the bridge, is an
end-of-test liveness check.

\begin{table}[t]
\centering
\caption{Fault detection results across all three DUTs.
  Global timeout: 1{,}000{,}000\,ns. EoT~=~end-of-test.
  \textbf{PASS}~=~scoreboard-invisible fault.}
\label{tab:detection}
\setlength{\tabcolsep}{3pt}
\begin{tabular}{@{}llccp{2.0cm}@{}}
\toprule
\textbf{Fault} & \textbf{DUT} & \textbf{Monitor} &
\textbf{Detect} & \textbf{Scoreboard} \\
\midrule
F1 & AHB-Lite DMA   & \texttt{desc\_prog} & 565\,ns  & MISSING: UID \\
F1 & AXI-Lite DMA   & \texttt{desc\_prog} & 725\,ns  & MISSING: UID \\
F1 & AHB2APB Bridge & \texttt{desc\_prog} & 335\,ns  & MISSING: UID \\
\midrule
F2 & AHB-Lite DMA   & \texttt{desc\_prog} & 1605\,ns & MISSING: UID \\
F2 & AXI-Lite DMA   & \texttt{desc\_prog} & 1625\,ns & MISSING: UID \\
F2 & AHB2APB Bridge & \texttt{apb\_err}   & 255\,ns  & ERROR: UID   \\
\midrule
F3 & AHB-Lite DMA   & \texttt{handshake}  & 725\,ns  & \textbf{PASS}\\
F3 & AXI-Lite DMA   & \texttt{handshake}  & 965\,ns  & \textbf{PASS}\\
F3 & AHB2APB Bridge & \texttt{lifecycle}  & EoT      & \textbf{PASS}\\
\bottomrule
\end{tabular}
\end{table}

\noindent\textbf{Scoreboard-invisible faults.}
F3 is particularly significant: the scoreboard reports \textsc{Pass}
on all three DUTs because the data path completes correctly.
The fault is a \emph{liveness} failure invisible to
correctness-only checking.
This result, consistent across three DUTs and two design patterns,
demonstrates that scoreboard checking and progress monitoring are
complementary: neither alone provides complete failure coverage.

Table~\ref{tab:qualitative} shows the qualitative engineer
experience for the AHB-Lite DMA experiment: the exact diagnostic
output visible with and without the framework for each fault class.

\begin{table}[t]
\centering
\caption{Engineer-visible diagnostic output per fault class
  (AHB-Lite DMA). Without the framework, every fault produces
  the same terminal message and requires multiple re-runs.}
\label{tab:qualitative}
\setlength{\tabcolsep}{3pt}
\scriptsize
\begin{tabular}{@{}p{0.55cm}p{2.9cm}p{3.7cm}@{}}
\toprule
\textbf{Fault} & \textbf{Without Framework} &
\textbf{With Framework} \\
\midrule
F1 & \texttt{\$fatal}: timeout, no context.
     3--5 re-runs, hours to root cause.
   & \texttt{CH1 ST\_READ beat\_count=1
     byte\_remain=12, UID=0xdead0001,
     stalled 10 cycles @ 565\,ns.}
     0 re-runs. \\
\midrule
F2 & \texttt{\$fatal}: timeout, no context.
     5--10 re-runs; 8 OOO descriptors
     to bisect manually.
   & \texttt{CH1 WRITEBACK STALL
     UID=0x00000014,
     cmpl\_addr=0xF400,
     stalled\_word=0, stuck 5 cycles @ 1605\,ns.}
     0 re-runs. \\
\midrule
F3 & \texttt{\$fatal}: timeout, no context.
     2--4 re-runs.
     \textbf{Scoreboard: PASS}
     (data path correct, invisible).
   & \texttt{CH1 ST\_IRQ
     UID=0xdead0003,
     IRQ\_CLEAR not received,
     5 cycles @ 725\,ns.}
     0 re-runs. \\
\bottomrule
\end{tabular}
\end{table}

\subsection{Detection Advantage}

\begin{figure}[t]
\centering
\begin{tikzpicture}
\begin{axis}[
  ybar, bar width=8pt,
  width=\columnwidth, height=5.0cm,
  xlabel={Fault / DUT},
  ylabel={Detection Time (ns)},
  ymode=log, ymin=100, ymax=10000000,
  log origin=infty,
  xtick=data,
  xticklabels={F1/AHB,F1/AXI,F1/APB,F2/AHB,F2/AXI,F2/APB,F3/AHB,F3/AXI},
  xticklabel style={font=\scriptsize,rotate=35,anchor=east},
  legend style={at={(0.5,0.98)},anchor=north,legend columns=2,
                font=\scriptsize,draw=gray!40,fill=white},
  ymajorgrids=true, grid style={dashed,gray!25},
  axis line style={gray!50}, tick style={gray!50},
  ylabel style={font=\small}, xlabel style={font=\small},
  enlarge x limits=0.08,
]
\addplot[fill=red!25,draw=red!50] coordinates {
  (1,1000000)(2,1000000)(3,1000000)
  (4,1000000)(5,1000000)
  (6,1000000)(7,1000000)(8,1000000)
};
\addplot[fill=green!45!black,draw=green!60!black,opacity=0.85,
  nodes near coords={\pgfmathprintnumber[fixed,precision=0]{\pgfplotspointmeta}}, point meta=explicit,
  every node near coord/.append style={font=\tiny,rotate=90,anchor=west}]
  coordinates {
  (1,565)[565](2,725)[725](3,335)[335]
  (4,1605)[1605](5,1625)[1625](6,255)[255]
  (7,725)[725](8,965)[965]
};
\legend{Global timeout (1{,}000{,}000\,ns), Framework detection}
\end{axis}
\end{tikzpicture}
\caption{Detection time: global timeout (red, 1{,}000{,}000\,ns)
  versus framework first-detection (green); the vertical axis is
  logarithmic. F3/APB is excluded
  as it is an end-of-test detection. In all eight real-time cases
  the framework fires between 255\,ns (F2/APB) and 1{,}625\,ns
  (F2/AXI), yielding $\Delta_{\mathrm{detect}} \geq 998{,}375$\,ns
  --- actionable diagnostics delivered without simulation restart
  or waveform dump.}
\label{fig:detection}
\end{figure}
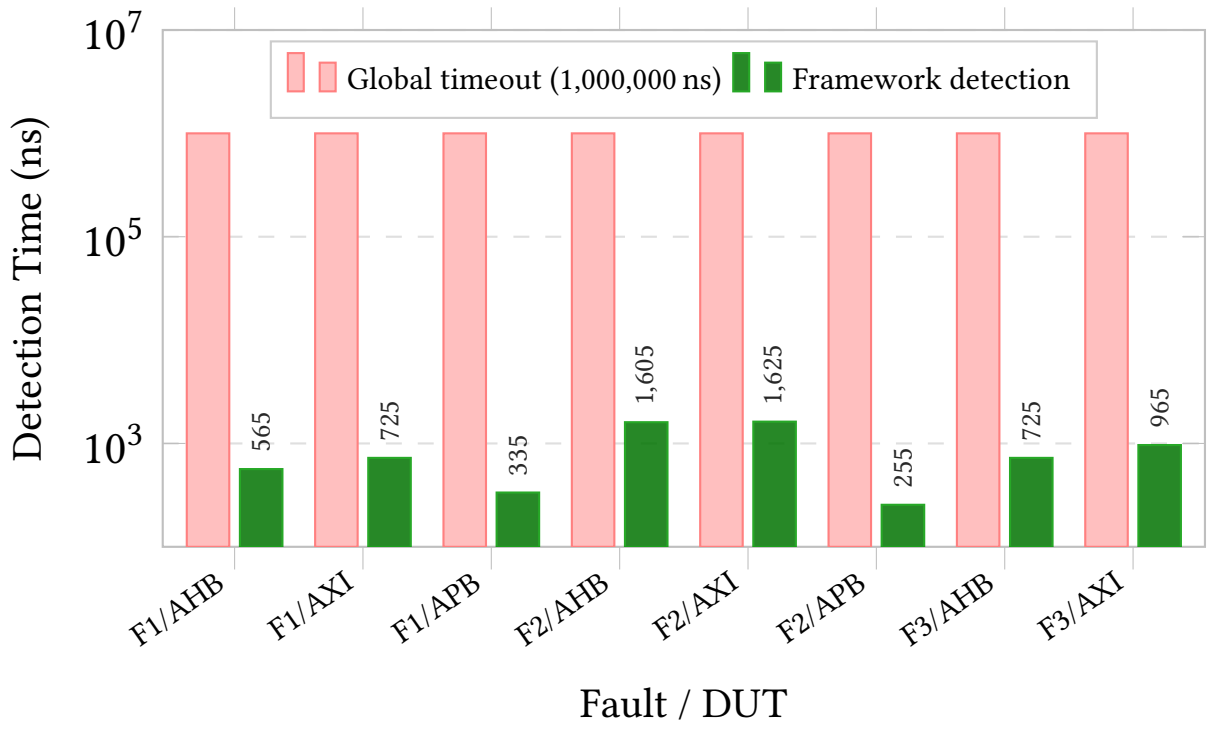

Figure~\ref{fig:detection} visualizes the detection advantage.
By Theorem~\ref{thm:detection}, the worst-case detection time
across all eight real-time fault scenarios is 1{,}625\,ns
(F2/AXI-Lite DMA), yielding
$\Delta_{\mathrm{detect}} = 1{,}000{,}000 - 1{,}625 = 998{,}375$\,ns
as the minimum detection advantage.
The best-case detection is 255\,ns (F2/AHB2APB Bridge),
yielding $\Delta_{\mathrm{detect}} = 999{,}745$\,ns.
In all cases, complete three-layer diagnostic reports are delivered
at first occurrence, requiring neither simulation restart nor
waveform dump.

\subsection{Framework Portability}

Subsystem-level environments combine several interface
components~\cite{kumar2026ch6}, so portability across protocols
directly affects how the framework scales to subsystems.

\begin{table}[t]
\centering
\caption{Framework portability metrics (actual \texttt{wc -l}
  counts). Shared monitors are byte-identical across all three
  protocols: zero modifications required.}
\label{tab:portability}
\setlength{\tabcolsep}{3pt}
\begin{tabular}{@{}lccc@{}}
\toprule
\textbf{Component} & \textbf{AHB} & \textbf{AXI} & \textbf{APB} \\
\midrule
\multicolumn{4}{@{}l}{\textit{Shared monitors (zero edits, LOC identical)}} \\
\quad\texttt{desc\_progress\_mon}  & \multicolumn{3}{c@{}}{119} \\
\quad\texttt{handshake\_mon}       & \multicolumn{3}{c@{}}{51}  \\
\quad\texttt{uid\_lifecycle\_trk}  & \multicolumn{3}{c@{}}{145} \\
\quad\texttt{debug\_if}            & \multicolumn{3}{c@{}}{38}  \\
\quad\textbf{Shared subtotal}      &
  \multicolumn{3}{c@{}}{\textbf{353 LOC, zero edits}} \\
\midrule
\multicolumn{4}{@{}l}{\textit{Protocol-specific components}} \\
\quad\texttt{ss\_telemetry\_agent} & 344 & 257 & 163 \\
\quad\texttt{protocol\_error\_mon} & --- & --- & 53  \\
\midrule
\textbf{Total framework LOC} & \textbf{697} & \textbf{610} &
  \textbf{569} \\
\midrule
DUT RTL LOC   & 1{,}260 & 937 & 586 \\
Monitor edits & 0       & 0   & 0   \\
\bottomrule
\end{tabular}
\end{table}

Table~\ref{tab:portability} presents portability metrics.
The shared monitor core (353 LOC) requires zero modifications
across all three protocols.
The telemetry agent varies from 163 to 344 lines, reflecting
protocol complexity and channel count rather than any framework
limitation.

\noindent\textbf{Runtime overhead.}
The framework imposes negligible wall-clock overhead.
Each monitor executes $\mathcal{O}(N_{\mathrm{ch}})$ integer
comparisons per clock cycle against cached status register
values --- no bus-functional model activity, no protocol
checking, no dynamic memory allocation, and no additional
RTL elaboration cost.
In the controlled experiments all three DUTs complete F1
in under one second of wall-clock time; the monitor
contribution is sub-millisecond and indistinguishable from
Questa tool startup overhead at this scale.
By construction, cost grows with channel count only ---
not with design complexity, transaction volume, or protocol
diversity.

\subsection{Three-Layer Report Example}

Listing~\ref{lst:report} shows a complete three-layer report from
the AHB-Lite DMA F2 experiment (missing completion,
\texttt{UID=0x00000014}):

\begin{lstlisting}[style=svstyle, caption={Three-layer telemetry
  report (AHB-Lite DMA F2). UID sourced exclusively from
  TB-side pending queue via cmpl\_addr lookup.},
  label=lst:report]
[DESC_MON] CH1 WRITEBACK STALL:
  wb_beat=0, stuck 5 cycles,
  cmpl_addr=0xf400 @ 1605 ns

[TEL/STALL] CH1 -> UID=0x00000014
  (pending queue, cmpl_addr=0xf400)

[SEQUENCE LAYER]
  Submit : 945 ns
  Src    : 0x1400  Dst: 0x2400
  Length : 16 bytes  Cmpl: 0xf400

[RTL LAYER] lifecycle (FROZEN)
  Channel : CH1
  State   : ST_WRITEBACK
  beat    : 0  (data xfer complete)

[BUS LAYER] desc_progress_monitor
  State   : ST_WRITEBACK
  Addr    : 0xf400
  Duration: >=5 cycles @ 1605 ns
\end{lstlisting}

This report establishes: (1)~\emph{which} descriptor is affected
(UID, source, destination); (2)~\emph{where} its journey
terminated (ST\_WRITEBACK, data transfer complete, completion
write stalled); (3)~\emph{what} the bus showed (stall address,
duration). An engineer can assign ownership --- memory subsystem
at \texttt{0xf400} --- without a single re-run.

\subsection{Impact on Re-runs and Debug Effort}

Debug, failure analysis and regression management practice is
treated in~\cite{kumar2026ch5}; here we report the effect of the
framework on re-runs in the controlled experiment.

\noindent\textbf{Re-run and waveform elimination.}
Table~\ref{tab:qualitative} shows the per-fault re-run counts
from the AHB-Lite DMA controlled experiment.
Without the framework, each fault required multiple re-runs with
progressively increasing waveform dump overhead:
F1 required 3--5~re-runs, F2 required 5--10~re-runs (one per
out-of-order descriptor bisection step), and F3 required
2--4~re-runs.
With the framework active, all three faults were classified at
first occurrence with \textbf{zero re-runs} and
\textbf{zero waveform dumps} --- the three-layer telemetry report
was sufficient for root-cause assignment without any additional
debug pass.
On the other two DUTs, all faults were likewise classified at first occurrence (Table~\ref{tab:detection}).

\section{Related Work}
\label{sec:related}

\noindent\textbf{UVM timeout mechanisms.}
UVM provides global simulation timeout via
\texttt{uvm\_root::set\_timeout}, phase timeout watchdogs,
objection drain time, and the \texttt{uvm\_heartbeat} mechanism
for per-component liveness monitoring~\cite{uvmref}.
On expiry, these mechanisms emit \texttt{UVM\_FATAL} but provide
no information about which transaction stalled, which FSM state
was frozen, or which protocol layer failed.
\texttt{uvm\_heartbeat} detects that a component stopped executing
but cannot identify which transaction caused the failure.
The proposed framework detects stalls within 5--10 cycles of
onset and emits an actionable three-layer report with full
transaction identity.

\noindent\textbf{SVA liveness assertions.}
SVA supports liveness via \texttt{s\_eventually}~\cite{sva2017}
but cannot carry transaction identity across protocol layers.
Tracking a UID from submission through FSM states to completion
writeback requires either a monolithic property spanning all layers
or per-ID \texttt{generate} instantiation --- impractical for
dynamic UID spaces. The proposed framework uses procedural TB-side
associative arrays to achieve the cross-layer correlation SVA
cannot express.

\noindent\textbf{Commercial protocol debug tools.}
Questa VIP and Cadence VIP analyzers perform real-time protocol
rule checking~\cite{mentorqvip,cadencevip} but classify only
which rule was violated, not which transaction caused it, and
each product is protocol-specific. The proposed framework's
shared monitor core detected all fault classes across three
protocols without protocol-specific assertions.

\noindent\textbf{Watchdog timers.}
Hardware watchdogs detect liveness failure by countdown
expiry~\cite{watchdog} but are binary --- fired or not --- with
no classification of failure mode or transaction context.
The proposed framework classifies the specific failure class and
identifies the exact transaction within cycles of onset.

\noindent\textbf{Generated monitors and LLM-based root-cause analysis.}
Goyal et al.~\cite{goyal2026} use LLMs to synthesise ready/valid
and credit-based deadlock monitors bound across SoC interfaces and
report an 80\% reduction in the generic ``hang'' bucket of their
SoC regressions.
Their contribution is automated authoring of interface monitors;
ours is cross-layer attribution through scenario-layer identity,
and generated monitors could supply the stall events consumed here.
Qiu et al.~\cite{qiu2025} evaluate LLMs on explaining root causes
of hardware design failures, and FVDebug~\cite{bai2025} builds
causal graphs from formal failure traces to rank root-cause
hypotheses.
Both infer cause after the fact from recorded artifacts, whereas
the proposed framework captures identity and RTL state at the
source, so no inference step is needed.
LLM-based generation of UVM testbenches~\cite{ye2025uvm2} and
block-level verification agents~\cite{wang2026ucagent} target
stimulus and checking rather than diagnosing hangs, and LLM
assertion generation from specifications~\cite{fang2024assertllm,
wu2025spec2assertion} produces functional properties whose
quality remains uneven: Pulavarthi et
al.~\cite{pulavarthi2025} report that off-the-shelf LLMs generate
a considerable fraction of incorrect assertions.

\noindent\textbf{Hardware transaction monitors.}
Liang et al.~\cite{liang2026} present AXI4 monitoring IP that
supervises timeouts at phase, channel, or ID granularity to detect
faults and restore interconnect liveness at run time.
Their ID-level variant identifies which ID stalled but cannot
isolate the specific transaction responsible.
That work targets silicon fault recovery; this paper targets
pre-silicon simulation, but the granularity trade-off parallels the
choice of match key in Section~\ref{sec:uid}.
Transaction-level post-silicon
debug~\cite{gharehbaghi2012,cao2020} starts from traces captured
on silicon, whereas the proposed framework attributes identity
during pre-silicon simulation.

\noindent\textbf{Failure triage and formal liveness.}
Poulos and Veneris~\cite{poulos2014,poulos2018} cluster failures
after regression using SAT-based debug information so that failures
sharing a root cause are binned together.
That operates on completed runs, whereas the proposed framework
classifies each timeout at first occurrence; the resulting failure
classes could serve as additional triage features.
VCDiag~\cite{luu2025} instead trains machine-learning models on
failing waveforms to point at the likely buggy RTL module, which
requires a recorded waveform of the failure.
Formal liveness verification addresses whether an RTL design can
hang: Verbeek and Schmaltz~\cite{verbeek2011} prove correct a
deadlock-detection algorithm for on-chip networks, Vigil~\cite{ke2026} targets scalable deductive liveness
proofs, AutoSVA~\cite{orenes2021autosva} generates formal
testbenches that check liveness and safety of module interactions,
and Borchers~\cite{borchers2025} applies liveness properties to
detect deadlocks and livelocks in FPGA-based SoCs.
This paper addresses diagnosing a hang that did occur in
simulation, including testbench-induced ones.

\noindent\textbf{Companion work.}
The framework here is one component of a broader AI-assisted
verification methodology~\cite{kumar2026ch1}; the
present paper contributes the concrete mechanism for isolating
timeout root causes.
Related papers address agentic generation of UVM
testbenches~\cite{kumar2026isvlsi} and the cost-effectiveness of
inference-time strategies in such workflows~\cite{kumar2026iclad};
the scenario-layer UID described here could be emitted by generated
testbenches.
Machine-learning detection of flaky tests in UVM
regressions~\cite{kumar2026wmed} targets non-deterministic
failures, whereas this work classifies timeouts deterministically at
first occurrence, so the two are complementary.

\noindent\textbf{Coverage-directed and learning-assisted verification.}
Machine learning has long been used to steer stimulus generation
from coverage feedback~\cite{ioannides2012}, and more recent work
selects tests by their likelihood of increasing functional
coverage~\cite{masamba2022}.
Surveys cover machine learning for design
verification~\cite{bennett2025} and directed test
generation~\cite{jayasena2024}.
These lines improve what a regression exercises; the present
framework addresses what is left when exercised stimulus hangs.

\noindent\textbf{Transaction tracking and debug automation.}
Out-of-order scoreboards using associative arrays are
well-established~\cite{bergeron2006}, and UVM provides
\texttt{begin\_tr}/\texttt{end\_tr} lifecycle recording.
However, these track transactions at a single observation point
and do not maintain per-UID FSM records with freeze-on-stall
semantics. Assertion-based design~\cite{foster2004} addresses
signal-level correctness but shares SVA's cross-layer limitation.
Bhatt et al.~\cite{bhatt2013} automate debug via coverage-driven
triggers, targeting coverage holes rather than liveness failures;
the proposed framework is complementary, classifying specifically
the liveness failure class that coverage-driven debug cannot.

\newpage
\section{Conclusion}
\label{sec:conclusion}

We have presented a progress-based timeout debug framework that
reframes simulation timeouts as forward-progress violations,
classifiable at first occurrence through UID-based transaction
tracking and protocol-agnostic progress monitoring.
The framework requires zero modifications to RTL, VIP, or protocol
infrastructure, and generalises beyond timeout scenarios: any
simulation hang caused by a stalled transaction lifecycle ---
in DMA engines, bridges, interconnects, or cache coherency agents
--- becomes classifiable at first occurrence without re-runs.

Experimental validation across three AMBA DUTs demonstrates
first-occurrence detection with zero re-runs and zero waveform
dumps on nine fault scenarios, including failures invisible to
conventional scoreboard checking.
A shared monitor core of 353 lines requires zero modification
across all three protocols.

Future work will extend the reference implementation
to credit-based flow control protocols and multi-IP subsystem
environments where the SS Monitor operates across a full VIP
boundary.

\bibliographystyle{ACM-Reference-Format}

\end{document}